\documentclass[twoside,11pt]{article}
\usepackage[preprint]{jmlr2e}

\makeatletter
\newsavebox\pandoc@box
\newcommand*\pandocbounded[1]{%
  \sbox\pandoc@box{#1}%
  \Gscale@div\@tempa{\textheight}{\dimexpr\ht\pandoc@box+\dp\pandoc@box\relax}%
  \Gscale@div\@tempb{\linewidth}{\wd\pandoc@box}%
  \ifdim\@tempb\p@<\@tempa\p@\let\@tempa\@tempb\fi
  \ifdim\@tempa\p@<\p@\scalebox{\@tempa}{\usebox\pandoc@box}%
  \else\usebox{\pandoc@box}%
  \fi%
}
\makeatother

\usepackage{algorithm}\usepackage{algpseudocode}\usepackage{xcolor}\usepackage{longtable,booktabs,array,calc}

\usepackage{acro}
\DeclareAcronym{if2}{
  short = IF2,
  long = iterated filtering 2
}
\DeclareAcronym{ad}{
  short = AD,
  long = automatic differentiation
}
\DeclareAcronym{dmop}{
  short = DMOP,
  long = differentiated measurement off-parameter
}
\DeclareAcronym{jit}{
  short = JIT,
  long = just-in-time
}
\DeclareAcronym{pif}{
  short = PIF,
  long = panel iterated filtering
}
\DeclareAcronym{mpif}{
  short = MPIF,
  long = marginalized panel iterated filtering
}
\ShortHeadings{Pypomp: POMP model inference in Python with JAX}{Abkemeier et al.}\firstpageno{1}\makeatletter\@ifpackageloaded{caption}{}{\usepackage{caption}}\AtBeginDocument{%
\ifdefined\contentsname
  \renewcommand*\contentsname{Table of contents}
\else
  \newcommand\contentsname{Table of contents}
\fi
\ifdefined\listfigurename
  \renewcommand*\listfigurename{List of Figures}
\else
  \newcommand\listfigurename{List of Figures}
\fi
\ifdefined\listtablename
  \renewcommand*\listtablename{List of Tables}
\else
  \newcommand\listtablename{List of Tables}
\fi
\ifdefined\figurename
  \renewcommand*\figurename{Figure}
\else
  \newcommand\figurename{Figure}
\fi
\ifdefined\tablename
  \renewcommand*\tablename{Table}
\else
  \newcommand\tablename{Table}
\fi
}\@ifpackageloaded{float}{}{\usepackage{float}}
\floatstyle{ruled}
\@ifundefined{c@chapter}{\newfloat{codelisting}{h}{lop}}{\newfloat{codelisting}{h}{lop}[chapter]}
\floatname{codelisting}{Listing}\makeatother\makeatletter\@ifpackageloaded{caption}{}{\usepackage{caption}}
\@ifpackageloaded{subcaption}{}{\usepackage{subcaption}}\makeatother

\usepackage{color}
\usepackage{fancyvrb}

\DefineVerbatimEnvironment{Highlighting}{Verbatim}{commandchars=\\\{\}}
\usepackage{framed}
\definecolor{shadecolor}{RGB}{241,243,245}
\newenvironment{Shaded}{\begin{snugshade}}{\end{snugshade}}

\newcommand{\ControlFlowTok}[1]{\textcolor[rgb]{0.00,0.23,0.31}{\textbf{#1}}}

\newcommand{\DecValTok}[1]{\textcolor[rgb]{0.68,0.00,0.00}{#1}}

\newcommand{\FloatTok}[1]{\textcolor[rgb]{0.68,0.00,0.00}{#1}}

\newcommand{\ImportTok}[1]{\textcolor[rgb]{0.00,0.46,0.62}{#1}}

\newcommand{\KeywordTok}[1]{\textcolor[rgb]{0.00,0.23,0.31}{\textbf{#1}}}
\newcommand{\NormalTok}[1]{\textcolor[rgb]{0.00,0.23,0.31}{#1}}
\newcommand{\OperatorTok}[1]{\textcolor[rgb]{0.37,0.37,0.37}{#1}}

\newcommand{\StringTok}[1]{\textcolor[rgb]{0.13,0.47,0.30}{#1}}

\title{Pypomp: Inference for partially observed Markov process models in
Python with JAX}

\author{%
      \name Aaron J. Abkemeier%
          \textsuperscript{1}%
         \email aaronabk@umich.edu \\
        \name Jun Chen%
          \textsuperscript{2}%
         \email j.chen@duke.edu \\
        \name Kevin Tan%
          \textsuperscript{3}%
         \email kevtan@wharton.upenn.edu \\
        \name Jesse Wheeler%
          \textsuperscript{4}%
         \email jesse.wheeler@usu.edu \\
        \name Bo Yang%
          \textsuperscript{5}%
         \email ybb@umich.edu \\
        \name Kunyang He%
          \textsuperscript{1}%
         \email hkunyang@umich.edu \\
        \name Jonathan Terhorst%
          \textsuperscript{1}%
         \email jonth@umich.edu \\
        \name Aaron A. King%
          \textsuperscript{6}%
         \email kingaa@umich.edu \\
        \name Giles Hooker%
          \textsuperscript{3}%
         \email ghooker@wharton.upenn.edu \\
        \name Edward L. Ionides%
          \textsuperscript{1}%
         \email ionides@umich.edu \\
  \AND
\addr \textsuperscript{1}University of Michigan, Department of
Statistics, 323 West Hall, 1085 South University, Ann Arbor, MI
48109-1107; \textsuperscript{2}Duke University, Department of
Statistical Science; \textsuperscript{3}University of
Pennsylvania, Department of Statistics and Data
Science; \textsuperscript{4}Utah State University, Department of
Mathematics \& Statistics; \textsuperscript{5}Columbia
University, Department of Marketing; \textsuperscript{6}University of
Michigan, Department of Ecology and Evolutionary Biology
}

\editor{} 

\begin{document}

\maketitle

\begin{abstract}
Nonlinear, non-Gaussian partially observed Markov process (POMP) models
arise in various areas including epidemiology, ecology, and robotics.
Model-based inferences typically involve computationally intensive Monte
Carlo methods. We introduce Pypomp, a Python library for data analysis
via POMP models that uses JAX to take advantage of GPU hardware,
automatic differentiation, and just-in-time compilation. Pypomp provides
a framework for model development and statistical inference, following
the approach of the extensively used pomp R package. Pypomp is designed
to have high performance: on our benchmark tasks, Pypomp running on one
GPU can filter as many particles per second as 16,000 CPU cores running
compiled pomp. Pypomp was also faster on these tasks than other
GPU-compatible particle filter libraries. Pypomp provides a
differentiable particle filter, with a tunable bias-variance tradeoff
for the log-likelihood gradient, enabling support for gradient-based
Bayesian and maximum likelihood methods.
\end{abstract}


\section{Introduction}\label{sec-intro}

Partially observed Markov process (POMP) models provide a flexible
framework for modeling dynamic systems. POMP models, also known as
state-space models or hidden Markov models, consist of a latent Markov
process observed via incomplete or noisy measurements. The task of
tracking latent states for a POMP model is called the filtering problem,
and filtering is closely related to the task of numerical evaluation of
the likelihood function.

Pypomp is a Python library combining advances in hardware, software, and
algorithms for POMP models, with an emphasis on inference via the
particle filter (PF). PF, also known as sequential Monte Carlo, provides
an estimate of the likelihood of a POMP model \citep{arulampalam02}. The
basic PF algorithm needs to simulate from the process model but does not
evaluate its transition probabilities, a property known as plug-and-play
(P\&P) \citep{breto09}. Pypomp provides P\&P inference methods extending
PF: maximum likelihood parameter estimation by iterated filtering (IF2)
\citep{ionides15}, Bayesian inference by particle Markov chain Monte
Carlo \citep{andrieu10}, and stochastic gradient descent (SGD) via a
differentiable particle filter (DPF) algorithm called a
measurement-off-parameter (MOP) particle filter \citep{tan24}. Pypomp
focuses on P\&P PF-based methods because they have proved effective in
scientific applications in epidemiology
\citep{subramanian21, fox22, wen24}, ecology
\citep{augermethe21, marino19, blackwood13}, finance \citep{breto14},
robotics \citep{jonschkowski18}, and other domains where nonlinear
mechanistic stochastic dynamic models are pertinent. Pypomp is not
limited to PF methods, and includes, for example, the approximate
Bayesian computation (ABC) P\&P algorithm of \citet{marjoram03}.

Pypomp provides a framework for specifying models and inference methods,
a range of pre-built models and methods, and diagnostic tools,
supporting complete data analysis workflows. Models and methods share an
interface so that new models can readily be analyzed using a range of
pre-existing methods, and new methods can be tested on pre-existing
models. These design features are inherited from the R package pomp
\citep{king16}. The method interface of Pypomp (and pomp) is not limited
to P\&P algorithms, though theoretical obstacles have limited the
practical scope of some non-P\&P algorithms such as
Expectation-Maximization and Markov chain Monte Carlo
\citep{roberts01, karppinen24}.

Pypomp leverages JAX \citep{bradbury18} to provide just-in-time (JIT)
compilation, automatic differentiation (AD), and the capability to run
on massively parallel hardware such as GPUs. When the state space is
small and discrete, or sufficiently close to linear Gaussian for
applicability of the extended or unscented Kalman filter, the Dynamax
library \citep{linderman25} provides JAX-based solutions. Other
JAX-based libraries providing PF and DPF methods for POMP models include
PFJAX \citep{lysy22}, cuthbert \citep{duffield26}, and dynestyx
\citep{waxman26}. PyDPF \citep{brady26} provides a DPF using PyTorch and
focuses on POMP models parameterized using neural networks. The
particles library \citep{chopin20} and pypfilt \citep{moss24} provide PF
without AD. Pypomp distinguishes itself from these other packages by (i)
following the design decisions of pomp that support a full data analysis
workflow and (ii) achieving superior performance on benchmark tests.

Pypomp compiles models with JAX's XLA compiler by default; on NVIDIA
GPUs, an optional CuTe backend translates them into CUDA kernels
\citep{thakkar23, cecka26}. With enough particles and independent
replications of an inference method, one GPU running the CuTe backend
runs iterated filtering as fast as 11,946 to 16,028 CPU cores running
pomp (Appendix \ref{sec-scaling}). Such replications are routine in
practice: practical likelihood maximization involves searching from many
initial parameter vectors, and Monte Carlo adjusted profile (MCAP)
confidence intervals \citep{ionides17}, implemented in Pypomp as
\texttt{mcap}, require maximizing the likelihood function over a grid of
parameter values. Profile likelihood approaches have been found
preferable to Fisher information for confidence interval construction
for linear Gaussian POMP models \citep{wheeler25arma}. MCAP algorithms
can lead to efficient inference even in a limit where the Monte Carlo
error grows with the amount of data \citep{ning21}.

Algorithms to take advantage of JIT compilation, AD, and GPUs are an
area of active development. Pypomp implements the MOP P\&P DPF algorithm
of \citet{tan24}, with the resulting derivative being called DMOP. The
\texttt{train} method implements DMOP with Adam SGD, and this is
especially effective when provided with an IF2 warm start \citep{tan24}.
Pypomp includes approximate inverse-CDF samplers without data-dependent
loops for use in \texttt{rproc} and \texttt{rmeas}
\citep{giles16, giles24, temme_beta92, temme92}. The exact
\texttt{jax.random} samplers loop through rejection sampling, which is
inefficient on GPUs, and its approximate samplers do not include the
binomial distribution. The Pypomp samplers include the binomial, run at
least as fast as the approximate \texttt{jax.random} samplers, and have
a Wasserstein distance from the true distribution of at most 0.002\% of
a standard deviation. Compared to the approximate \texttt{jax.random}
samplers, the Wasserstein distances for the Pypomp samplers are 112 to
909 times smaller for Poisson and gamma (Appendix \ref{sec-samplers}).

\begin{table}

\caption{\label{tbl-timing}Comparing Pypomp on GPU to compiled pomp on
CPU for 36 iterated filtering runs. For the PanelPOMP model, we used the
panelPomp extension of pomp \citep{breto25}. Time is the wall-clock time
for 36 CPU cores or one RTX PRO 6000 Blackwell GPU. Cores is
36\(\times\) the ratio of the CPU and GPU wall time, estimating the
equivalent throughput of a number of pomp CPU cores. Peak is the highest
value for Cores obtained in the scaling tests of Appendix
\ref{sec-scaling}.}

\centering{

\setlength{\tabcolsep}{4pt}
\begin{tabular*}{\linewidth}{@{\extracolsep{\fill}}lrrrrrrr@{}}
\toprule
 & pomp & \multicolumn{3}{c}{Pypomp, XLA} & \multicolumn{3}{c}{Pypomp, CuTe} \\
\cmidrule(lr){3-5} \cmidrule(lr){6-8}
Model & Time/s & Time/s & Cores & Peak & Time/s & Cores & Peak \\
\midrule
Cholera, Dhaka & 1,609 & 26.0 & 2,229 & 3,918 & 34.4 & 1,682 & 15,928 \\
Measles, London & 2,923 & 26.3 & 3,993 & 5,881 & 49.2 & 2,137 & 16,028 \\
Measles, 4-town panel & 8,262 & 86.0 & 3,460 & 4,356 & 79.6 & 3,736 & 11,946 \\
S\&P 500 & 643 & 24.2 & 958 & 8,586 & 25.2 & 919 & 12,217 \\
\bottomrule
\end{tabular*}

}

\end{table}%

\section{POMP Modeling in Pypomp}\label{sec-pomp}

Let \(\{X(t), t_0 \leq t \leq t_{N}\}\) denote the latent process, and
write \(Y_{1:N}\) for the measurement process at observation times
\(t_{1:N}\). Let \(Y_n\) be conditionally independent of the other
latent states and measurements given \(X_n=X(t_n)\). The resulting POMP
model is specified by its initial state distribution,
\(f_{X_0}(x_0 ; \theta)\), state transition density
\(f_{X_{n+1}|X_{n}}(x_{n+1} | x_{n} ; \theta)\), and measurement density
\(f_{Y_n|X_n}(y_n| x_n; \theta)\), where \(\theta\) denotes a vector of
model parameters. For P\&P methods, it suffices to specify a simulator
for \(f_{X_0}(x_0 ; \theta)\) known as \texttt{rinit}, a simulator for
\(f_{X_{n+1}|X_{n}}(x_{n+1} | x_{n} ; \theta)\) known as \texttt{rproc},
a simulator for \(f_{Y_n|X_n}(y_n| x_n; \theta)\) known as
\texttt{rmeas}, and an evaluator for \(f_{Y_n|X_n}(y_n| x_n; \theta)\)
known as \texttt{dmeas}. The user passes JAX-compatible code for these
functions, and data consisting of observed values \(y^*_{1:N}\), to
build a \texttt{Pomp} class model object using the \texttt{Pomp}
constructor function. Tutorials are available at
\url{https://github.com/pypomp/tutorials}. Pypomp includes models for
historical monthly cholera mortality in Dhaka, Bangladesh
(\texttt{pypomp.models.dhaka}), historical weekly measles cases in
London, UK (\texttt{pypomp.models.UKMeasles.pomp}), daily log returns of
the S\&P 500 index (\texttt{pypomp.models.spx}), and a panel model for
measles cases in up to 1,422 urban and rural districts in England and
Wales (\texttt{pypomp.models.UKMeasles.panel\_pomp}).

A collection of POMP models is a PanelPOMP \citep{breto20}, and each
constituent POMP is called a \emph{unit}. Parameters may be
unit-specific or shared between units. Marginalized panel iterated
filtering (MPIF, implemented as \texttt{PanelPomp.mif})
\citep{wheeler25} and \texttt{train} provide likelihood maximization for
models of class \texttt{PanelPomp}.

Below, we demonstrate maximum likelihood estimation with IF2
(\texttt{Pomp.mif}) followed by refinement using SGD (\texttt{train})
and then log-likelihood evaluation using PF (\texttt{pfilter}), on the
\texttt{spx} model. Each method stores its convergence records,
execution time, and arguments in the \texttt{results\_history} attribute
of the \texttt{Pomp} object, enabling sequential method chaining and
diagnostic investigation by helper methods such as \texttt{traces}.

\par\noindent\begin{minipage}{\linewidth}

\phantomsection\label{spx-inference-workflow}
\begin{Shaded}
\begin{Highlighting}[]
\ImportTok{import}\NormalTok{ pypomp }\ImportTok{as}\NormalTok{ pp, jax}
\NormalTok{spx\_obj }\OperatorTok{=}\NormalTok{ pp.models.spx()}
\NormalTok{spx\_obj.mif(J}\OperatorTok{=}\DecValTok{1000}\NormalTok{, M}\OperatorTok{=}\DecValTok{10}\NormalTok{, key}\OperatorTok{=}\NormalTok{jax.random.key(}\DecValTok{1}\NormalTok{), rw\_sd}\OperatorTok{=}\NormalTok{pp.RWSigma(}
\NormalTok{    sigmas}\OperatorTok{=}\NormalTok{\{}\StringTok{"mu"}\NormalTok{: }\FloatTok{0.02}\NormalTok{, }\StringTok{"kappa"}\NormalTok{: }\FloatTok{0.02}\NormalTok{, }\StringTok{"theta"}\NormalTok{: }\FloatTok{0.02}\NormalTok{,}
            \StringTok{"xi"}\NormalTok{: }\FloatTok{0.02}\NormalTok{, }\StringTok{"rho"}\NormalTok{: }\FloatTok{0.02}\NormalTok{, }\StringTok{"V\_0"}\NormalTok{: }\FloatTok{0.1}\NormalTok{\},}
\NormalTok{    init\_names}\OperatorTok{=}\NormalTok{[}\StringTok{"V\_0"}\NormalTok{]).geometric\_cooling(a}\OperatorTok{=}\FloatTok{0.5}\NormalTok{))}
\NormalTok{spx\_obj.train(J}\OperatorTok{=}\DecValTok{1000}\NormalTok{, M}\OperatorTok{=}\DecValTok{10}\NormalTok{, optimizer}\OperatorTok{=}\NormalTok{pp.Adam(), eta}\OperatorTok{=}\NormalTok{pp.LearningRate(}
\NormalTok{    \{name: }\FloatTok{0.001} \ControlFlowTok{for}\NormalTok{ name }\KeywordTok{in}\NormalTok{ spx\_obj.canonical\_param\_names\}}
\NormalTok{    ).geometric\_decay(decay\_rate}\OperatorTok{=}\FloatTok{0.5}\NormalTok{, M}\OperatorTok{=}\DecValTok{10}\NormalTok{))}
\NormalTok{spx\_obj.pfilter(J}\OperatorTok{=}\DecValTok{1000}\NormalTok{, reps}\OperatorTok{=}\DecValTok{10}\NormalTok{)}
\end{Highlighting}
\end{Shaded}

\end{minipage}\par\medskip

We compared Pypomp on an NVIDIA RTX PRO 6000 Blackwell GPU with pomp on
36-core Intel Xeon Gold 6154 or Gold 6254 CPU nodes, noting that pomp
has comparable speed to other high-performance CPU-based packages for
POMP models \citep{fitzjohn20} when the pomp model code is compiled.
Table~\ref{tbl-timing} shows four models with different performance
bottlenecks that can be encountered in practice (details in Appendix
\ref{sec-benchmarks}). Efficiency peaks when the GPU is saturated, and
for small tasks CuTe's longer compilation can outweigh its faster
iterations (Appendix \ref{sec-scaling}).

To assess the speed of Pypomp compared to other particle filter
libraries, we ran the same particle filter workloads in five other
Python libraries on GPU or CPU (Appendix \ref{sec-libraries}). Once
compiled, Pypomp was the fastest of these libraries on all four models:
with the same random variable samplers, \texttt{pfjax} and
\texttt{cuthbert} took 2.9 to 8.5 times as long as Pypomp with its CuTe
backend.

\section{Governance and Acknowledgments}\label{sec-conclusion}

The source code and unit tests (including linear Gaussian validation)
are at \url{https://github.com/pypomp/pypomp}, and cross-checks against
pomp are at \url{https://github.com/pypomp/quant}. The project is run by
the Pypomp organization (\url{https://github.com/pypomp}) under
democratic governance rules welcoming community contributions. This work
is supported by National Science Foundation grants OAC-2607869 and
OAC-2607870. The developers acknowledge coding assistance from AI models
by OpenAI, Anthropic, and Google.

\appendix

\section{Full benchmark results}\label{sec-benchmarks}

The four benchmark models stress different aspects of PF and related
algorithms, which helps locate performance bottlenecks.

\textbf{Cholera, Dhaka.} The cholera model of \citet{king08} has 600
monthly observations with 20 Euler steps between each, and each step
updates a stochastic differential equation with one normal draw. The
process model is cheap, but there are many steps between resamples, so
this model isolates the per-step overhead inside the process model.

\textbf{Measles, London.} The measles model of \citet{he10} has weekly
case reports from 1950 to 1963 and takes a daily Euler step,
interpolating covariates and drawing binomial, gamma, and Poisson random
variables at every step. It has a relatively expensive process model, so
it isolates how the GPU handles heavy computation per particle, while
testing the fast samplers in \texttt{pypomp.random} (Appendix
\ref{sec-samplers}).

\textbf{Measles, 4-town panel.} The panel model fits the same measles
model to London, Halesworth, Hastings, and Cardiff jointly, with some
parameters shared across towns and the rest specific to each town. MPIF
\citep{wheeler25} filters the towns sequentially within each iteration,
so an iteration costs about four single-town iterations with the same
number of particles in flight. This model tests the panel methods used
in Appendix \ref{sec-big-measles-details}. With the default XLA backend,
its IF2 ratio of R pomp CPU time to GPU time is lower than for the
London model because R runs it relatively fast, likely because the
random variate generators in R can take a cheaper route for the smaller
parameter values of the smaller towns.

\textbf{S\&P 500.} The stochastic volatility model of \citet{breto14}
has 3,523 daily log returns and takes one step of its process model per
observation, with a single normal draw. Each step between resamples is
very cheap, so fixed per-observation costs such as resampling can
dominate.

\begin{table}

\caption{\label{tbl-timing-full}Wall-clock time in seconds for IF2 and
for particle filter (PF) evaluation described in Appendix
\ref{sec-benchmarks}, for Pypomp 1.5.0. Pypomp IF2 and PF times include
JIT compilation. Pypomp GPU times are with its default XLA backend and
with its CuTe backend. Software ratio is the pomp (or panelPomp) time
divided by the Pypomp time on a 36-core node, and total ratio is the
pomp time divided by the Pypomp GPU time with each backend. These
workloads do not saturate the GPU, so the total ratios understate its
throughput; the peak columns of Table~\ref{tbl-timing} give the GPU's
highest measured IF2 throughput. }

\centering{

\setlength{\tabcolsep}{4pt}
\begin{tabular*}{\linewidth}{@{\extracolsep{\fill}}llrrrrrrr@{}}
\toprule
 & & pomp & \multicolumn{3}{c}{Pypomp} & \multicolumn{3}{c}{Ratio} \\
\cmidrule(lr){4-6} \cmidrule(lr){7-9}
 & & & & \multicolumn{2}{c}{1 GPU} & & \multicolumn{2}{c}{Total} \\
\cmidrule(lr){5-6} \cmidrule(lr){8-9}
Model & Task & 36 cores & 36 cores & XLA & CuTe & Software & XLA & CuTe \\
\midrule
Cholera, Dhaka & IF2 & 1,609 & 360 & 26.0 & 34.4 & 4.5$\times$ & 62$\times$ & 47$\times$ \\
 & PF & 380 & 63.1 & 3.7 & 6.0 & 6.0$\times$ & 102$\times$ & 63$\times$ \\
Measles, London & IF2 & 2,923 & 1,104 & 26.3 & 49.2 & 2.6$\times$ & 111$\times$ & 59$\times$ \\
 & PF & 895 & 313 & 14.6 & 5.5 & 2.9$\times$ & 61$\times$ & 164$\times$ \\
Measles, 4-town panel & IF2 & 8,262 & 4,392 & 86.0 & 79.6 & 1.9$\times$ & 96$\times$ & 104$\times$ \\
 & PF & 2,252 & 1,221 & 36.3 & 11.5 & 1.8$\times$ & 62$\times$ & 196$\times$ \\
S\&P 500 & IF2 & 643 & 203 & 24.2 & 25.2 & 3.2$\times$ & 27$\times$ & 26$\times$ \\
 & PF & 32.0 & 7.1 & 1.8 & 1.7 & 4.5$\times$ & 18$\times$ & 19$\times$ \\
\bottomrule
\end{tabular*}

}

\end{table}%

Table~\ref{tbl-timing} benchmarks Pypomp 1.5.0\footnote{The benchmarks
  ran Pypomp 1.5.0rc1, a release candidate whose code is identical to
  the release named here.} against pomp 6.3 and panelPomp 1.7.0.0. All
Pypomp, \texttt{pfjax}, and \texttt{cuthbert} runs in this paper used
JAX 0.12.1. R pomp and Pypomp run the same workload in a given
benchmark. CPU runs used 36-core nodes with Intel Xeon Gold 6154 or Gold
6254 processors (3.00 GHz and 3.10 GHz, respectively; the clock-speed
difference is negligible for these comparisons), and GPU runs used one
NVIDIA RTX PRO 6000 Blackwell Server Edition. Each benchmark runs 36 IF2
searches from the same starting points and then runs replicate particle
filters at each search's IF2 estimate, with as many particles per filter
as per search. The cholera and both measles benchmarks use 5,000
particles, 100 IF2 iterations, and 36 particle filter replicates, and
the S\&P 500 benchmark uses 1,000 particles, 200 iterations, and 24
replicates.

Fitting the measles model of \citet{he10} to all 1,422 towns and cities
for 1950--1963 took one GPU running the CuTe backend 14 hours, including
likelihood evaluation, versus an estimated 4.8 months for R on a 36-core
node, extrapolating linearly from panelPomp's cost on the 4-town panel
(Appendix \ref{sec-big-measles-details}). Thus, Pypomp enables a
scientific analysis that was previously considered infeasible
\citep{becker17}.

Table~\ref{tbl-timing-full} extends Table~\ref{tbl-timing} with IF2 and
particle filter times for Pypomp on a 36-core CPU node like those used
for R pomp. Pypomp on CPU was 1.8 to 6.0 times faster than R pomp, and
moving Pypomp to the GPU with the default XLA backend makes it another
4.1 to 51 times faster. These workloads are sized for R and too small to
saturate the GPU, so the GPU ratios understate what the GPU can do. At
these sizes, the CuTe backend's longer compilation outweighs its faster
iterations: its IF2 was slower than XLA's for every model except the
4-town measles panel. At its peak throughput in the scaling tests
(Appendix \ref{sec-scaling}), one GPU runs IF2 109 to 239 times as fast
as R on the 36-core node with the default XLA backend, and 332 to 445
times as fast with the CuTe backend.

\section{Comparison with other particle filter
libraries}\label{sec-libraries}

Table~\ref{tbl-libraries} benchmarks the PF workloads of
Table~\ref{tbl-timing-full} in other Python PF libraries, with each
model written as a user of that library would write it. Every library
runs the bootstrap PF with the same number of particles and filtering
operations as in Table~\ref{tbl-timing-full}. The GPU libraries ran on
one RTX PRO 6000 Blackwell Server Edition, the GPU model used in
Table~\ref{tbl-timing}, with the same Pypomp release. Dynamax
\citep{linderman25} is not included in this comparison since its only
particle filter is a Rao--Blackwellized filter for switching linear
Gaussian models.

\begin{table}

\caption{\label{tbl-libraries}Wall-clock time in seconds for the
particle filter benchmarks of Table~\ref{tbl-timing-full} in Pypomp
1.5.0 with its default XLA backend and with its CuTe backend and Philox
generator, \texttt{pfjax} 0.0.3rc1+5b52b50, \texttt{cuthbert} 0.1.1
(JAX), \texttt{pydpf} 1.2.3 (PyTorch, with \texttt{torch.compile}),
\texttt{particles} 0.3, and \texttt{pypfilt} 0.8.7 (NumPy). GPU times
are from one RTX PRO 6000 Blackwell Server Edition; for each model, the
first row is the time for a call with the filter already compiled, and
the second row, in parentheses, is the first call, which includes JIT
compilation. On the measles models, \texttt{pfjax} and \texttt{cuthbert}
draw their binomial, gamma, and Poisson variables with the
\texttt{pypomp.random} samplers that Pypomp uses (Appendix
\ref{sec-samplers}), and \texttt{pydpf}, \texttt{particles}, and
\texttt{pypfilt} use their frameworks' exact samplers; the cholera and
S\&P 500 models draw only normal variables. \texttt{particles} and
\texttt{pypfilt} run only on CPUs; their times are the time for one
filter on one core, multiplied by the number of filters and divided by
36. The last column is Pypomp (default XLA backend) on a 36-core CPU
node, measured in the benchmarks of Table~\ref{tbl-timing-full}. }

\centering{

\small\setlength{\tabcolsep}{3.5pt}
\begin{tabular*}{\linewidth}{@{\extracolsep{\fill}}lrrrrrrrr@{}}
\toprule
 & \multicolumn{5}{c}{1 GPU} & \multicolumn{3}{c}{36 CPU cores} \\
\cmidrule(lr){2-6} \cmidrule(lr){7-9}
 & \multicolumn{2}{c}{Pypomp} & & & & & & \\
\cmidrule(lr){2-3}
\raisebox{2ex}[0pt][0pt]{Model} & XLA & CuTe & \texttt{pfjax} & \texttt{cuthbert} & \texttt{pydpf} & \texttt{particles} & \texttt{pypfilt} & Pypomp \\
\midrule
Cholera, Dhaka & 1.7 & 0.85 & 2.5 & 2.7 & 6.5 & 159 & 331 & 61.5 \\
 & (2.6) & (4.0) & (3.4) & (3.8) & (15.1) &  &  & (63.1) \\
Measles, London & 7.1 & 2.2 & 10.9 & 11.3 & 51.9 & 750 & 964 & 309 \\
 & (11.0) & (4.2) & (16.5) & (14.9) & (58.5) &  &  & (313) \\
Measles, 4-town panel & 28.2 & 8.3 & 38.5 & 40.7 & 99.0 & 2,102 & 2,875 & 1,204 \\
 & (32.5) & (10.5) & (43.8) & (44.1) & (105) &  &  & (1,221) \\
S\&P 500 & 0.21 & 0.15 & 0.56 & 1.2 & 0.63 & 14.8 & 167 & 5.9 \\
 & (0.99) & (1.2) & (1.3) & (1.9) & (3.0) &  &  & (7.1) \\
\bottomrule
\end{tabular*}

}

\end{table}%

Table~\ref{tbl-libraries} gives two times for each GPU library: a call
with the filter already compiled, and the first call, which includes JIT
compilation. IF2 compiles its filter once and then runs it at every
iteration, so in an IF2 search with hundreds of iterations the compiled
time dominates, and we compare the libraries by it below, against Pypomp
with its default XLA backend.

On the cholera and measles models, \texttt{pfjax} and \texttt{cuthbert}
took 1.4 to 1.6 times as long as Pypomp, drawing on the measles models
with the same \texttt{pypomp.random} samplers. The PyTorch library
\texttt{pydpf} took 3.5 to 7.3 times as long as Pypomp on the cholera
and measles models. With its default backend, Pypomp was the fastest GPU
library on all four models, both once compiled and on the first call,
and its CuTe backend ran the compiled filter a further 1.4 to 3.4 times
as fast as its default XLA backend. Notably, compilation time makes up a
smaller fraction of the total runtime for parameter estimation methods
that require repeated particle filtering, giving Pypomp a stronger edge
in such applications.

The CPU-only libraries \texttt{particles} and \texttt{pypfilt} were
timed on one core, and we scaled each time to 36 cores assuming perfect
scaling, which is biased in their favor since it ignores the cost of
parallelization. The last column gives Pypomp on a 36-core CPU node like
those in Table~\ref{tbl-timing-full}, measured rather than projected.
Even under the perfect-scaling assumption, \texttt{particles} took 1.7
to 2.6 times as long as Pypomp on CPU, and \texttt{pypfilt} took 2.4 to
28.2 times as long.

\section{GPU scaling tests}\label{sec-scaling}

\begin{figure}

\centering{

\pandocbounded{\includegraphics[keepaspectratio]{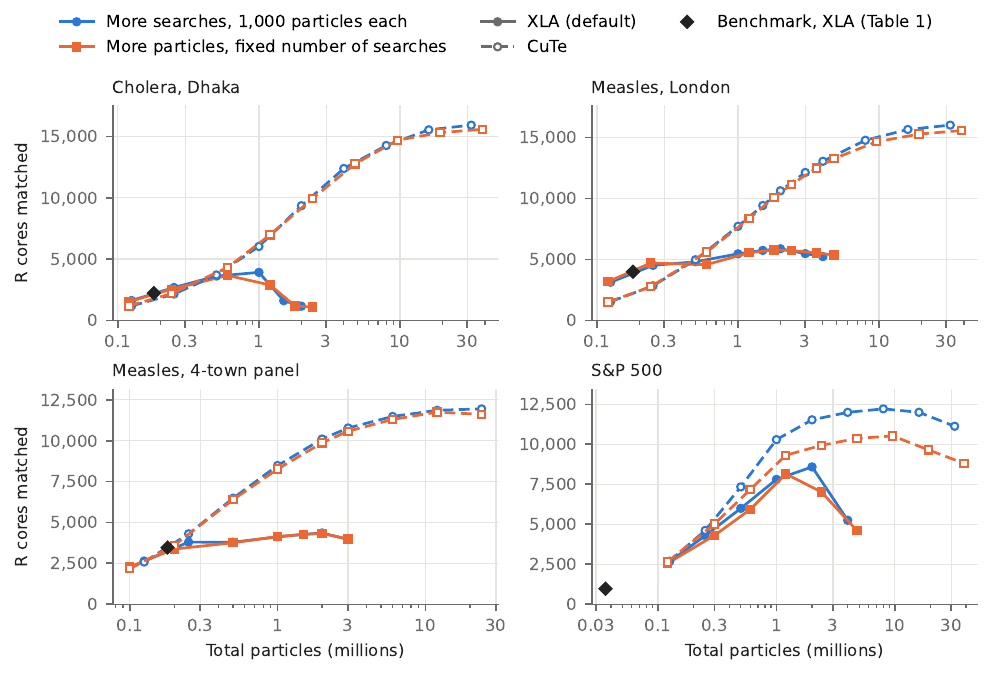}}

}

\caption{\label{fig-scaling}IF2 throughput on one GPU, as the number of
CPU cores running R that the GPU matches, against the total number of
particles in flight. Blue adds searches of 1,000 particles each; orange
adds particles to each of 100 or 120 searches. Solid lines with filled
markers use the default XLA backend of Pypomp 1.5.0, and dashed lines
with hollow markers use its CuTe backend. Each configuration ran 3 or 10
IF2 iterations, projected to the benchmark's number. The x-axes use a
log scale. }

\end{figure}

The benchmarks in Table~\ref{tbl-timing} and Table~\ref{tbl-timing-full}
use a configuration suitable for CPU computation, which does not give
the GPU enough work to reach its highest throughput for every model. The
scaling tests in quant ran IF2 on one RTX PRO 6000 Blackwell Server
Edition GPU with more particles in flight, added in two ways: more
searches of 1,000 particles each, or more particles for each of a fixed
number of searches. Each configuration, with \(K\) searches of \(J\)
particles each (\(KJ\) total particles in flight), ran in its own
process and ran a short IF2 search of \(m\) iterations twice, taking
\(t_{\mathrm{cold}}\) seconds on the first run and \(t_{\mathrm{warm}}\)
seconds on the second (excluding JIT compilation). Projecting to the
benchmark's \(M\) IF2 iterations with compilation included gives the
throughput, in particles filtered per second, \[
\frac{K J M}{(t_{\mathrm{cold}} - t_{\mathrm{warm}}) + M \, t_{\mathrm{warm}} / m}.
\] Each core in the pomp benchmark ran one search of \(J_{\mathrm{R}}\)
particles for \(M\) iterations in \(t_{\mathrm{R}}\) seconds, giving a
single-core throughput of \(J_{\mathrm{R}} M / t_{\mathrm{R}}\);
dividing the GPU throughput by this rate gives the number of CPU cores
running pomp that the GPU matches. The highest value of this ratio over
the scaling tests is the XLA peak column of Table~\ref{tbl-timing},
compared there and in Figure~\ref{fig-scaling} against the Cores column
measured directly in the full-length timing benchmark, where \(K = 36\),
\(J = J_{\mathrm{R}}\), and \(t_{\mathrm{GPU}}\) includes compilation
over all \(M\) iterations without projection, reducing the ratio to
\(36 \, t_{\mathrm{R}} / t_{\mathrm{GPU}}\). The scaling comparisons
assume that pomp's time per particle per iteration does not depend on
the number of particles or searches.

Figure~\ref{fig-scaling} shows the results. With the default XLA
backend, for every model, throughput peaks at between 1.0 and 2.0
million particles and falls or plateaus at larger sizes. The S\&P 500
model scales the most from the benchmark because the benchmark, with
cheap steps and few particles, leaves the GPU mostly idle. For this
model, adding searches beats adding particles per search at a given
total number of particles by an average of 7\%. Consequently, there is
not a large difference in speed between adding searches or particles per
search on the GPU in terms of scaling with total particles.

The results above use JAX's default XLA compiler, which runs each Euler
step of the process model as a sequence of GPU kernels that pass
intermediate values through GPU memory. Alternatively, we can use
Pypomp's optional CuTe backend, which is faster after compilation due to
using the CuTe DSL of NVIDIA's CUTLASS library
\citep{thakkar23, cecka26} to translate the process and measurement
models into CUDA kernels that keep each particle's state on the chip
between observations. We achieve even more speed by drawing random
numbers with Pypomp's implementation of the Philox4x32-10 generator of
\citet{salmon11}. We reran the same scaling tests with this backend,
extended to as many as 38.4 million particles. Its compilation takes
longer, 8 to 37 seconds per configuration against 3 to 10 seconds for
XLA, but its IF2 iterations are faster, and its highest throughput
matches 11,946 to 16,028 CPU cores running R, the CuTe peak column of
Table~\ref{tbl-timing}. CuTe's throughput keeps rising to much larger
sizes than XLA's (Figure~\ref{fig-scaling}). For the S\&P 500 model, it
peaks at 8.0 million particles when adding searches and 9.6 million when
adding particles per search, and then falls. For the other models, it
changed by less than 3\% over the last doubling of particles, so larger
configurations are unlikely to match many more cores.

With the CuTe backend, each million particles used about 117 MB for the
S\&P 500 model, 268 MB for the 4-town panel, 252 MB for the London
measles model, and 492 MB for the cholera model, whether particles were
added as searches or per search. At the largest configurations it ran,
the default XLA backend used about as much memory as CuTe.

\section{Random variable samplers}\label{sec-samplers}

\begin{table}

\caption{\label{tbl-samplers}Time in nanoseconds per draw for the
default \texttt{pypomp.random} samplers in Pypomp 1.5.0 and for
\texttt{jax.random} 0.12.1 with \texttt{method="exact"} (Exact) and
\texttt{method="approximate"} (Approx.), with parameters spread across
the values where the samplers switch algorithms. GPU times are from one
RTX PRO 6000 Blackwell Server Edition, for batches of 1,000,000 draws
with the default XLA backend and inside a CuTe \texttt{rproc} kernel
with the Philox generator; CPU times are from one Intel Xeon Gold 6154
core, for batches of 100,000 draws. \texttt{jax.random} has no
approximate binomial sampler, and its exact samplers do not run inside
CuTe kernels. Max \(10^6\,W_1/\sigma\) is the largest exact Wasserstein
distance between a sampler's distribution and the true distribution over
a grid of parameter values, in millionths of the standard deviation. }

\centering{

\footnotesize\setlength{\tabcolsep}{2.5pt}
\begin{tabular*}{\linewidth}{@{\extracolsep{\fill}}lrrrrrrrrrr@{}}
\toprule
& \multicolumn{3}{c}{GPU, XLA} & \multicolumn{2}{c}{GPU, CuTe} & \multicolumn{3}{c}{CPU core} & \multicolumn{2}{c}{Max $10^6\,W_1/\sigma$} \\
\cmidrule(lr){2-4} \cmidrule(lr){5-6} \cmidrule(lr){7-9} \cmidrule(lr){10-11}
Distribution & Pypomp & Exact & Approx. & Pypomp & Approx. & Pypomp & Exact & Approx. & Pypomp & Approx. \\
\midrule
Poisson & 0.018 & 1.1 & 0.025 & 0.011 & 0.015 & 40 & 449 & 41 & 0.81 & 91 \\
Binomial & 0.023 & 1.1 & --- & 0.010 & --- & 49 & 500 & --- & 17 & --- \\
Gamma & 0.025 & 0.73 & 0.027 & 0.015 & 0.015 & 46 & 1,023 & 60 & 0.44 & 403 \\
\bottomrule
\end{tabular*}

}

\end{table}%

\texttt{jax.random} draws Poisson, binomial, and gamma random variables
exactly with rejection samplers, which loop a random number of times per
draw. This is poorly adapted to GPU architecture, since GPU threads that
run synchronously wait for the slowest one. To address this,
\texttt{jax.random} also has approximate Poisson and gamma samplers
without loops (\texttt{method="approximate"}), but none for the
binomial. \texttt{pypomp.random} provides approximate inverse-CDF
samplers without data-dependent loops for all three distributions. By
default, each evaluates a rational approximation to an asymptotic
expansion of the inverse CDF: Giles's expansion for the Poisson
\citep{giles16}, Temme's inversion of the incomplete beta function for
the binomial \citep{temme_beta92, giles24}, and an expansion in a
standard normal variate for the gamma, applied at a boosted shape
parameter for accuracy at small shapes
\citep{temme92, luu15, stuart62, sanathanan63}. The Poisson and binomial
samplers sum the probability mass function exactly for small counts.

Table~\ref{tbl-samplers} gives the time per draw of each sampler. On
every platform, the \texttt{pypomp.random} samplers were at least as
fast as the approximate \texttt{jax.random} samplers. Since each sampler
is a deterministic function of uniform variates, we computed the
Wasserstein distance between its distribution and the true distribution
exactly, without sampling, over a grid of parameter values: we ran the
Poisson and binomial samplers on all \(2^{23}\) float32 uniforms that
\texttt{jax.random.uniform} can return, and integrated over the uniform
for the gamma. The largest distance for the \texttt{pypomp.random}
samplers was 0.002\% of a standard deviation. The approximate
\texttt{jax.random} samplers were 112 to 909 times further from the true
distribution. In the London measles benchmark, the approximate
\texttt{jax.random} Poisson and gamma samplers, in place of those of
\texttt{pypomp.random}, made IF2 9\% slower with XLA and 10\% slower
with CuTe. The loops in the exact \texttt{jax.random} samplers are
costly: on the GPU with XLA, they took 29 to 60 times as long per draw
as the \texttt{pypomp.random} samplers, and in the London measles
benchmark they made IF2 52 times slower and particle filtering 24 times
slower.

\section{England and Wales measles fit}\label{sec-big-measles-details}

We ran 36 MPIF searches, each with 10,000 particles for 200 iterations,
and evaluated each endpoint with 36 particle filter replicates of 5,000
particles. We then combined the best estimate for each town across
searches and evaluated the result with another 36 replicates.
Table~\ref{tbl-big-measles} gives the time for each stage on one GPU
with Pypomp 1.5.0 and its CuTe backend.

\begin{table}

\caption{\label{tbl-big-measles}Wall-clock time for fitting the measles
model to all towns in England and Wales. Pypomp times were measured on
one GPU, with Pypomp 1.5.0 and its CuTe backend. R panelPomp times are
estimates for a 36-core CPU node, extrapolated from the 4-town panel in
Table~\ref{tbl-timing-full}\(\hspace{0.4mm}.\) }

\centering{

\setlength{\tabcolsep}{4pt}
\begin{tabular*}{\linewidth}{@{\extracolsep{\fill}}lrr@{}}
\toprule
 & Pypomp (1 GPU) & R \texttt{panelPomp} \\
Stage & CuTe & 36 cores (estimated) \\
\midrule
IF2 & 13.1 hours & 136.0 days \\
PF, all search endpoints & 47 minutes & 9.3 days \\
PF, combined estimate & 3 minutes & 6.2 hours \\
\textbf{Total} & 14.0 hours & 145.5 days \\
\bottomrule
\end{tabular*}

}

\end{table}%

For comparison, we estimated how long the same computation would take
with panelPomp on a 36-core CPU node. We measured panelPomp's cost per
particle, per IF2 iteration, and per town on the 4-town panel in
Table~\ref{tbl-timing-full}, which covers the same period with the same
daily time step, and scaled it linearly to the full computation. We
assume panelPomp fits the towns jointly with MPIF, as Pypomp did, so
each search runs on one core and does not parallelize across units ---
this would be necessary in the general case when using shared
parameters. By this estimate, R would need about 4.8 months, 250 times
longer than the GPU with the CuTe backend, and about 14.3 years on a
single core, so the GPU delivered the throughput of about 9,009 CPU
cores running R. The wall-clock time can be reduced further by spreading
the searches over multiple GPUs.

\section*{References}\label{references}
\addcontentsline{toc}{section}{References}

\renewcommand{\bibsection}{}
\bibliography{references.bib}

\begin{thebibliography}{45}
\providecommand{\natexlab}[1]{#1}
\providecommand{\url}[1]{\texttt{#1}}
\expandafter\ifx\csname urlstyle\endcsname\relax
  \providecommand{\doi}[1]{doi: #1}\else
  \providecommand{\doi}{doi: \begingroup \urlstyle{rm}\Url}\fi

\bibitem[Andrieu et~al.(2010)Andrieu, Doucet, and Holenstein]{andrieu10}
Christophe Andrieu, Arnaud Doucet, and Roman Holenstein.
\newblock Particle {Markov} chain {Monte Carlo} methods.
\newblock \emph{Journal of the Royal Statistical Society: Series B (Statistical
  Methodology)}, 72\penalty0 (3):\penalty0 269--342, 2010.
\newblock \doi{10.1111/j.1467-9868.2009.00736.x}.

\bibitem[Arulampalam et~al.(2002)Arulampalam, Maskell, Gordon, and
  Clapp]{arulampalam02}
M.~Sanjeev Arulampalam, Simon Maskell, Neil Gordon, and Tim Clapp.
\newblock A tutorial on particle filters for online nonlinear/non-{Gaussian}
  {Bayesian} tracking.
\newblock \emph{IEEE Transactions on Signal Processing}, 50\penalty0
  (2):\penalty0 174--188, 2002.
\newblock \doi{10.1109/78.978374}.

\bibitem[Auger-M{\'e}th{\'e} et~al.(2021)Auger-M{\'e}th{\'e}, Newman, Cole,
  Empacher, Gryba, King, Leos-Barajas, Mills~Flemming, Nielsen, Petris, and
  Thomas]{augermethe21}
Marie Auger-M{\'e}th{\'e}, Ken Newman, Diana Cole, Fanny Empacher, Rowenna
  Gryba, Aaron~A. King, Vianey Leos-Barajas, Joanna Mills~Flemming, Anders
  Nielsen, Giovanni Petris, and Len Thomas.
\newblock A guide to state-space modeling of ecological time series.
\newblock \emph{Ecological Monographs}, 91\penalty0 (4):\penalty0 e01470, 2021.
\newblock \doi{10.1002/ecm.1470}.

\bibitem[Becker and Grenfell(2017)]{becker17}
Alexander~D. Becker and Bryan~T. Grenfell.
\newblock {tsiR}: An {R} package for time-series susceptible-infected-recovered
  models of epidemics.
\newblock \emph{PLOS One}, 12\penalty0 (9):\penalty0 e0185528, 2017.
\newblock \doi{10.1371/journal.pone.0185528}.

\bibitem[Blackwood et~al.(2013)Blackwood, Streicker, Altizer, and
  Rohani]{blackwood13}
Julie~C. Blackwood, Daniel~G. Streicker, Sonia Altizer, and Pejman Rohani.
\newblock Resolving the roles of immunity, pathogenesis, and immigration for
  rabies persistence in vampire bats.
\newblock \emph{Proceedings of the National Academy of Sciences}, 110\penalty0
  (51):\penalty0 20837--20842, 2013.
\newblock \doi{10.1073/pnas.1308817110}.

\bibitem[Bradbury et~al.(2018)Bradbury, Frostig, Hawkins, Johnson, Katariya,
  Leary, Maclaurin, Necula, Paszke, Vander{P}las, Wanderman-{M}ilne, and
  Zhang]{bradbury18}
James Bradbury, Roy Frostig, Peter Hawkins, Matthew~James Johnson, Yash
  Katariya, Chris Leary, Dougal Maclaurin, George Necula, Adam Paszke, Jake
  Vander{P}las, Skye Wanderman-{M}ilne, and Qiao Zhang.
\newblock {JAX}: Composable transformations of {Python}+{NumPy} programs, 2018.
\newblock URL \url{http://github.com/jax-ml/jax}.

\bibitem[Brady et~al.(2026)Brady, Cox, Li, and Elvira]{brady26}
John-Joseph Brady, Benjamin Cox, Yunpeng Li, and Víctor Elvira.
\newblock {PyDPF}: A {Python} package for differentiable particle filtering.
\newblock \emph{arXiv:2510.25693v4}, 2026.
\newblock \doi{10.48550/arXiv.2510.25693}.

\bibitem[Bret{\'o}(2014)]{breto14}
Carles Bret{\'o}.
\newblock On idiosyncratic stochasticity of financial leverage effects.
\newblock \emph{Statistics \& Probability Letters}, 91:\penalty0 20--26, 2014.
\newblock \doi{10.1016/j.spl.2014.04.003}.

\bibitem[Bret{\'o} et~al.(2009)Bret{\'o}, He, Ionides, and King]{breto09}
Carles Bret{\'o}, Daihai He, Edward~L. Ionides, and Aaron~A. King.
\newblock Time series analysis via mechanistic models.
\newblock \emph{The Annals of Applied Statistics}, 3\penalty0 (1):\penalty0
  319--348, 2009.
\newblock \doi{10.1214/08-AOAS201}.

\bibitem[Bret{\'o} et~al.(2020)Bret{\'o}, Ionides, and King]{breto20}
Carles Bret{\'o}, Edward~L. Ionides, and Aaron~A. King.
\newblock Panel data analysis via mechanistic models.
\newblock \emph{Journal of the American Statistical Association}, 115\penalty0
  (531):\penalty0 1178--1188, 2020.
\newblock \doi{10.1080/01621459.2019.1604367}.

\bibitem[Bretó et~al.(2025)Bretó, Wheeler, King, and Ionides]{breto25}
Carles Bretó, Jesse Wheeler, Aaron~A. King, and Edward~L. Ionides.
\newblock {panelPomp}: Analysis of panel data via partially observed {Markov}
  processes in {R}.
\newblock \emph{The R Journal}, 17\penalty0 (1):\penalty0 180--199, 2025.
\newblock ISSN 2073-4859.
\newblock \doi{10.32614/RJ-2025-009}.

\bibitem[Cecka(2026)]{cecka26}
Cris Cecka.
\newblock {CuTe} layout representation and algebra.
\newblock \emph{arXiv:2603.02298}, 2026.
\newblock \doi{10.48550/arXiv.2603.02298}.

\bibitem[Chopin and Papaspiliopoulos(2020)]{chopin20}
Nicolas Chopin and Omiros Papaspiliopoulos.
\newblock \emph{An Introduction to Sequential {Monte Carlo}}.
\newblock Springer, 2020.
\newblock \doi{10.1007/978-3-030-47845-2}.

\bibitem[Duffield et~al.(2026)Duffield, Iqbal, and Corenflos]{duffield26}
Samuel Duffield, Sahel Iqbal, and Adrien Corenflos.
\newblock {cuthbert}, 2026.
\newblock URL \url{https://github.com/state-space-models/cuthbert}.

\bibitem[FitzJohn et~al.(2021)FitzJohn, Knock, Whittles, Perez-Guzman, Bhatia,
  Guntoro, Watson, Whittaker, Ferguson, Cori, Baguelin, and Lees]{fitzjohn20}
Richard~G. FitzJohn, Edward~S. Knock, Lilith~K. Whittles, Pablo~N.
  Perez-Guzman, Sangeeta Bhatia, Fernando Guntoro, Oliver~J. Watson, Charles
  Whittaker, Neil~M. Ferguson, Anne Cori, Marc Baguelin, and John~A. Lees.
\newblock Reproducible parallel inference and simulation of stochastic state
  space models using odin, dust, and mcstate.
\newblock \emph{Wellcome Open Research}, 5:\penalty0 288, 2021.
\newblock \doi{10.12688/wellcomeopenres.16466.2}.

\bibitem[Fox et~al.(2022)Fox, Lachmann, Tec, Pasco, Woody, Du, Wang, Ingle,
  Javan, Dahan, Gaither, Escott, Adler, Johnston, Scott, and Meyers]{fox22}
Spencer~J. Fox, Michael Lachmann, Mauricio Tec, Remy Pasco, Spencer Woody,
  Zhanwei Du, Xutong Wang, Tanvi~A. Ingle, E.~Javan, Maytal Dahan, Kelly
  Gaither, Mark~E. Escott, Stephen~I. Adler, S.~Claiborne Johnston, James~G.
  Scott, and Lauren~A. Meyers.
\newblock Real-time pandemic surveillance using hospital admissions and
  mobility data.
\newblock \emph{Proceedings of the National Academy of Sciences}, 119\penalty0
  (7):\penalty0 e2111870119, 2022.
\newblock \doi{10.1073/pnas.2111870119}.

\bibitem[Giles(2016)]{giles16}
Michael~B. Giles.
\newblock Algorithm 955: Approximation of the inverse {Poisson} cumulative
  distribution function.
\newblock \emph{ACM Transactions on Mathematical Software}, 42\penalty0
  (1):\penalty0 1--22, 2016.
\newblock \doi{10.1145/2699466}.

\bibitem[Giles and Beentjes(2024)]{giles24}
Michael~B. Giles and Casper Beentjes.
\newblock Approximation of an inverse of the incomplete beta function.
\newblock In Kevin Buzzard, Alicia Dickenstein, Bettina Eick, Anton Leykin, and
  Yue Ren, editors, \emph{Mathematical Software – ICMS 2024}, volume 14749 of
  \emph{Lecture Notes in Computer Science}, pages 207--214. Springer Nature
  Switzerland, Cham, 2024.
\newblock \doi{10.1007/978-3-031-64529-7_22}.

\bibitem[He et~al.(2010)He, Ionides, and King]{he10}
Daihai He, Edward~L. Ionides, and Aaron~A. King.
\newblock Plug-and-play inference for disease dynamics: Measles in large and
  small populations as a case study.
\newblock \emph{Journal of the Royal Society Interface}, 7\penalty0
  (43):\penalty0 271--283, 2010.
\newblock \doi{10.1098/rsif.2009.0151}.

\bibitem[Ionides et~al.(2015)Ionides, Nguyen, Atchad{\'e}, Stoev, and
  King]{ionides15}
Edward~L. Ionides, Dao Nguyen, Yves Atchad{\'e}, Stilian Stoev, and Aaron~A.
  King.
\newblock Inference for dynamic and latent variable models via iterated,
  perturbed {Bayes} maps.
\newblock \emph{Proceedings of the National Academy of Sciences}, 112\penalty0
  (3):\penalty0 719--724, 2015.
\newblock \doi{10.1073/pnas.1410597112}.

\bibitem[Ionides et~al.(2017)Ionides, Bret{\'o}, Park, Smith, and
  King]{ionides17}
Edward~L. Ionides, Carles Bret{\'o}, Joonha Park, R.~Alexander Smith, and
  Aaron~A. King.
\newblock {Monte Carlo} profile confidence intervals for dynamic systems.
\newblock \emph{Journal of the Royal Society Interface}, 14\penalty0
  (132):\penalty0 20170126, 2017.
\newblock \doi{10.1098/rsif.2017.0126}.

\bibitem[Jonschkowski et~al.(2018)Jonschkowski, Rastogi, and
  Brock]{jonschkowski18}
Rico Jonschkowski, Divyam Rastogi, and Oliver Brock.
\newblock Differentiable particle filters: End-to-end learning with algorithmic
  priors.
\newblock \emph{Robotics: Science and Systems XIV}, 2018.
\newblock \doi{10.48550/arXiv.1805.11122}.

\bibitem[Karppinen et~al.(2024)Karppinen, Singh, and Vihola]{karppinen24}
Santeri Karppinen, Sumeetpal~S. Singh, and Matti Vihola.
\newblock Conditional particle filters with bridge backward sampling.
\newblock \emph{Journal of Computational and Graphical Statistics}, 33\penalty0
  (2):\penalty0 364--378, 2024.
\newblock \doi{10.1080/10618600.2023.2231514}.

\bibitem[King et~al.(2008)King, Ionides, Pascual, and Bouma]{king08}
Aaron~A. King, Edward~L. Ionides, Mercedes Pascual, and Menno~J. Bouma.
\newblock Inapparent infections and cholera dynamics.
\newblock \emph{Nature}, 454\penalty0 (7206):\penalty0 877--880, 2008.
\newblock \doi{10.1038/nature07084}.

\bibitem[King et~al.(2016)King, Nguyen, and Ionides]{king16}
Aaron~A. King, Dao Nguyen, and Edward~L. Ionides.
\newblock Statistical inference for partially observed {Markov} processes via
  the {R} package pomp.
\newblock \emph{Journal of Statistical Software}, 69\penalty0 (12):\penalty0
  1--43, 2016.
\newblock \doi{10.18637/jss.v069.i12}.

\bibitem[Linderman et~al.(2025)Linderman, Chang, Harper-Donnelly, Kara, Li,
  Duran-Martin, and Murphy]{linderman25}
Scott~W. Linderman, Peter Chang, Giles Harper-Donnelly, Aleyna Kara, Xinglong
  Li, Gerardo Duran-Martin, and Kevin Murphy.
\newblock Dynamax: A {Python} package for probabilistic state space modeling
  with {JAX}.
\newblock \emph{Journal of Open Source Software}, 10\penalty0 (108):\penalty0
  7069, 2025.
\newblock \doi{10.21105/joss.07069}.

\bibitem[Luu(2015)]{luu15}
Thomas Luu.
\newblock Efficient and accurate parallel inversion of the gamma distribution.
\newblock \emph{SIAM Journal on Scientific Computing}, 37\penalty0
  (1):\penalty0 C122--C141, 2015.
\newblock \doi{10.1137/14095875X}.

\bibitem[Lysy et~al.(2022)Lysy, Subramani, Ramkissoon, Wu, Ko, and
  Chopra]{lysy22}
Martin Lysy, Pranav Subramani, Jonathan Ramkissoon, Mohan Wu, Michelle Ko, and
  Kanika Chopra.
\newblock {PFJAX}: Particle filtering in {JAX}, 2022.
\newblock URL \url{https://github.com/mlysy/pfjax}.

\bibitem[Marino et~al.(2019)Marino, Peacor, Bunnell, Vanderploeg, Pothoven,
  Elgin, Bence, Jiao, and Ionides]{marino19}
John~A. Marino, Jr., Scott~D. Peacor, David~B. Bunnell, Henry~A. Vanderploeg,
  Steven~A. Pothoven, Ashley~K. Elgin, James~R. Bence, Jing Jiao, and Edward~L.
  Ionides.
\newblock Evaluating consumptive and nonconsumptive predator effects on prey
  density using field time-series data.
\newblock \emph{Ecology}, 100\penalty0 (3):\penalty0 e02583, 2019.
\newblock \doi{10.1002/ecy.2583}.

\bibitem[Marjoram et~al.(2003)Marjoram, Molitor, Plagnol, and
  Tavaré]{marjoram03}
Paul Marjoram, John Molitor, Vincent Plagnol, and Simon Tavaré.
\newblock {Markov} chain {Monte Carlo} without likelihoods.
\newblock \emph{Proceedings of the National Academy of Sciences}, 100\penalty0
  (26):\penalty0 15324--15328, 2003.
\newblock \doi{10.1073/pnas.0306899100}.

\bibitem[Moss(2024)]{moss24}
Robert Moss.
\newblock pypfilt: A particle filter for {Python}.
\newblock \emph{Journal of Open Source Software}, 9\penalty0 (96):\penalty0
  6276, 2024.
\newblock \doi{10.21105/joss.06276}.

\bibitem[Ning et~al.(2021)Ning, Ionides, and Ritov]{ning21}
Ning Ning, Edward~L. Ionides, and Ya'acov Ritov.
\newblock Scalable {Monte Carlo} inference and rescaled local asymptotic
  normality.
\newblock \emph{Bernoulli}, 27\penalty0 (4):\penalty0 2532--2555, 2021.
\newblock \doi{10.3150/20-BEJ1321}.

\bibitem[Roberts and Stramer(2001)]{roberts01}
Gareth~O. Roberts and Osnat Stramer.
\newblock On inference for partially observed nonlinear diffusion models using
  the {Metropolis-Hastings} algorithm.
\newblock \emph{Biometrika}, 88\penalty0 (3):\penalty0 603--621, 2001.
\newblock \doi{10.1093/biomet/88.3.603}.

\bibitem[Salmon et~al.(2011)Salmon, Moraes, Dror, and Shaw]{salmon11}
John~K. Salmon, Mark~A. Moraes, Ron~O. Dror, and David~E. Shaw.
\newblock Parallel random numbers: As easy as 1, 2, 3.
\newblock In \emph{Proceedings of 2011 International Conference for High
  Performance Computing, Networking, Storage and Analysis}, pages 16:1--16:12.
  Association for Computing Machinery, 2011.
\newblock \doi{10.1145/2063384.2063405}.

\bibitem[Sanathanan and Koerner(1963)]{sanathanan63}
C.~Sanathanan and J.~Koerner.
\newblock Transfer function synthesis as a ratio of two complex polynomials.
\newblock \emph{IEEE Transactions on Automatic Control}, 8\penalty0
  (1):\penalty0 56--58, 1963.
\newblock \doi{10.1109/TAC.1963.1105517}.

\bibitem[Stuart(1962)]{stuart62}
Alan Stuart.
\newblock Gamma-distributed products of independent random variables.
\newblock \emph{Biometrika}, 49\penalty0 (3--4):\penalty0 564--565, 1962.
\newblock \doi{10.1093/biomet/49.3-4.564}.

\bibitem[Subramanian et~al.(2021)Subramanian, He, and Pascual]{subramanian21}
Rahul Subramanian, Qixin He, and Mercedes Pascual.
\newblock Quantifying asymptomatic infection and transmission of {COVID}-19 in
  {New York City} using observed cases, serology, and testing capacity.
\newblock \emph{Proceedings of the National Academy of Sciences}, 118\penalty0
  (9):\penalty0 e2019716118, 2021.
\newblock \doi{10.1073/pnas.2019716118}.

\bibitem[Tan et~al.(2026)Tan, Abkemeier, He, Hooker, and Ionides]{tan24}
Kevin Tan, Aaron~J. Abkemeier, Kunyang He, Giles Hooker, and Edward~L. Ionides.
\newblock Automatic differentiation for inference on partially observed
  {Markov} process models.
\newblock \emph{arXiv:2407.03085v2}, 2026.
\newblock \doi{10.48550/arXiv.2407.03085}.

\bibitem[Temme(1992{\natexlab{a}})]{temme92}
Nico~M. Temme.
\newblock Asymptotic inversion of incomplete gamma functions.
\newblock \emph{Mathematics of Computation}, 58\penalty0 (198):\penalty0
  755--764, 1992{\natexlab{a}}.
\newblock \doi{10.1090/S0025-5718-1992-1122079-8}.

\bibitem[Temme(1992{\natexlab{b}})]{temme_beta92}
Nico~M. Temme.
\newblock Asymptotic inversion of the incomplete beta function.
\newblock \emph{Journal of Computational and Applied Mathematics}, 41\penalty0
  (1):\penalty0 145--157, 1992{\natexlab{b}}.
\newblock ISSN 0377-0427.
\newblock \doi{10.1016/0377-0427(92)90244-R}.

\bibitem[Thakkar et~al.(2023)Thakkar, Ramani, Cecka, Shivam, Lu, Yan, Kosaian,
  Hoemmen, Wu, Kerr, Nicely, Merrill, Blasig, Atluri, Qiao, Majcher, Springer,
  Hohnerbach, Wang, and Gupta]{thakkar23}
Vijay Thakkar, Pradeep Ramani, Cris Cecka, Aniket Shivam, Honghao Lu, Ethan
  Yan, Jack Kosaian, Mark Hoemmen, Haicheng Wu, Andrew Kerr, Matt Nicely, Duane
  Merrill, Dustyn Blasig, Aditya Atluri, Fengqi Qiao, Piotr Majcher, Paul
  Springer, Markus Hohnerbach, Jin Wang, and Manish Gupta.
\newblock {CUTLASS}, 2023.
\newblock URL \url{https://github.com/NVIDIA/cutlass}.

\bibitem[Waxman et~al.(2026)Waxman, Batenkov, Feser, Zane, Bingham, Marzouk,
  and Levine]{waxman26}
Daniel Waxman, Dmitry Batenkov, John Feser, Andy Zane, Eli Bingham, Youssef
  Marzouk, and Matthew~E. Levine.
\newblock Dynestyx: A probabilistic programming library for dynamical systems.
\newblock \emph{arXiv:2606.16985}, 2026.
\newblock \doi{10.48550/arXiv.2606.16985}.

\bibitem[Wen et~al.(2024)Wen, Yin, Li, Peng, and He]{wen24}
Li~Wen, Yi~Yin, Qiong Li, Zhihang Peng, and Daihai He.
\newblock Modeling the co-circulation of influenza and {COVID}-19 in {Hong
  Kong}, {China}.
\newblock \emph{Advances in Continuous and Discrete Models}, 2024:\penalty0 32,
  2024.
\newblock \doi{10.1186/s13662-024-03830-7}.

\bibitem[Wheeler and Ionides(2025)]{wheeler25arma}
Jesse Wheeler and Edward~L. Ionides.
\newblock Revisiting inference for {ARMA} models: Improved fits and superior
  confidence intervals.
\newblock \emph{PLOS One}, 20\penalty0 (10):\penalty0 e0333993, 2025.
\newblock \doi{10.1371/journal.pone.0333993}.

\bibitem[Wheeler et~al.(2025)Wheeler, Abkemeier, and Ionides]{wheeler25}
Jesse Wheeler, Aaron~J. Abkemeier, and Edward~L. Ionides.
\newblock Iterating marginalized {Bayes} maps for likelihood maximization with
  application to nonlinear panel models.
\newblock \emph{arXiv:2511.17438}, 2025.
\newblock \doi{10.48550/arXiv.2511.17438}.

\end{thebibliography}

\end{document}